\documentclass[pre,twocolumn,showpacs,superscriptaddress,floatfix, nofootinbib,reprint, amsmath,amssymb,aps,longbibliography]{revtex4-2}

\usepackage{graphicx}% Include figure files
\usepackage{dcolumn}% Align table columns on decimal point
\usepackage{bm}% bold math
\usepackage{braket}
\usepackage{float, quantikz, adjustbox, graphicx}
\graphicspath{{./images/}}
\usepackage[caption=false]{subfig}
\usepackage{bbold}

\usepackage{tabularray}
\usepackage[colorlinks=True,citecolor=blue,linkcolor=blue,urlcolor=blue]{hyperref}
\usepackage[T1]{fontenc}

\tikzset{
operator/.append style={fill=white!20},
}
\tikzset{U1/.style={
    minimum width=1cm,
    minimum height=1cm,
}}

\tikzset{U1last/.style={
    minimum width=1cm,
    minimum height=1cm
}}

\tikzset{U1lastdag/.style={
    minimum width=1cm,
    minimum height=1cm,
}}

\tikzset{U2/.style={
    minimum width=1cm,
    minimum height=1cm,
}}

\begin{document}
%\preprint{APS/123-QED}

\title{Exactly solvable trajectories in a one-dimensional Anderson model}% Force line breaks with \\
 
\author{S. Kh. Muminov}
\email{solehm@mail.ru}
\affiliation{Russian Quantum Center, Skolkovo, Moscow 121205, Russia}
\affiliation{Moscow Institute of Physics and Technology, Institutsky lane 9, Dolgoprudny, Moscow region,
141700, Russia}
\author{M. S. Bahovadinov}
\email{m.bahovadinov@rqc.ru}
\affiliation{Russian Quantum Center, Skolkovo, Moscow 121205, Russia}
\affiliation{Moscow Institute of Physics and Technology, Institutsky lane 9, Dolgoprudny, Moscow region,
141700, Russia}
\affiliation{Laboratory for Condensed Matter Physics, National Research University Higher School of Economics, Moscow, 101000, Russia}

\author{G. V. Shlyapnikov}%
\affiliation{Russian Quantum Center, Skolkovo, Moscow 121205, Russia}
\affiliation{Moscow Institute of Physics and Technology, Institutsky lane 9, Dolgoprudny, Moscow region,
141700, Russia}
\affiliation{Universit\'e Paris-Saclay, CNRS, LPTMS, 91405 Orsay, France}

\newcommand{\beginsupplement}{%
        \setcounter{table}{0}
        \renewcommand{\thetable}{S\arabic{table}}%
        \setcounter{figure}{0}
        \renewcommand{\thefigure}{S\arabic{figure}}%
     }

\begin{abstract}
We identify two exactly solvable trajectories in the disorder strength - energy plane in the one-dimensional Anderson model with a specially constructed finite-variance distribution of on-site energies. Using the Riccati representation of the Schrödinger equation, we obtain the exact stationary density as an equally weighted mixture of two Cauchy densities. This construction yields closed-form expressions for the Lyapunov exponent and  the density of states along the trajectories, and also the full gradient of the Lyapunov exponent in the energy–disorder plane. We further show that the solvable trajectories correspond to quarter and three-quarter spectral filling, independently of the disorder strength. A Fourier-based approach is developed to determine the first-order energy correction to the stationary density and the second-order correction to the Lyapunov exponent. The analytical and semi-analytical results are supported by transfer-matrix simulations.
\end{abstract}

%\keywords{Suggested keywords}%Use showkeys class option if keyword
                              %display desired
\maketitle

%\tableofcontents
\section{Introduction}\label{sec:intro}
Anderson localization is a fundamental phenomenon in disordered quantum systems, arising from the destructive interference of waves scattered by a random potential. Since Anderson's seminal work~\cite{anderson1958absence}, the localization properties of disordered systems have attracted considerable  interest. It is generally accepted that in one-dimensional systems with uncorrelated diagonal disorder, all eigenstates are exponentially localized~\cite{MottTwose,Borland,thouless1972relation,Ishii}, and their spatial decay is characterized by the Lyapunov exponent, which is the inverse localization length. Despite the apparent simplicity of the Anderson model in one dimension, obtaining analytical expressions for the Lyapunov exponent at an arbitrary disorder strength and energy remains a challenging problem. For weak disorder, conventional perturbation theory provides the leading contribution  to the Lyapunov exponent~\cite{derrida1984lyapounov,kappus1981anomaly,sarker1982inverse, thouless1972relation, molinary_1992, Izrailev1, Izrailev2,Sepehrinia}. Besides weak-disorder analytical treatment, various numerical approaches have been also developed~\cite{Kramer1,Kramer2, kang2011unified,Mainieri1992,Barnes,Evnin}

In contrast to the weak-disorder perturbation theory, motivated by the numerical results of Refs.~\cite{Kramer1,Kramer2}, Kappus and Wegner~\cite{kappus1981anomaly} demonstrated that this approximation fails at the band center due to resonant effects associated with the underlying lattice structure. Subsequent studies using transfer operators~\cite{sarker1982inverse} and generalized perturbative expansions~\cite{derrida1984lyapounov} further clarified the origin of this anomaly and revealed similar effects at other commensurate energies. The anomalous behavior is also reflected in the statistical properties of wavefunction amplitudes and phases~\cite{kravtsov2009one,Yudson2}.

More recently, the crossover between the band-center anomaly and conventional perturbation theory has been described using a universal scaling parameter relating energy to disorder strength~\cite{kang2011unified}. The influence of the disorder distribution itself has also attracted considerable attention. In particular, asymmetric disorder distributions were shown to modify the Lyapunov exponent near the band center~\cite{feng2019localization}, while anomalous localization behavior was demonstrated for heavy-tailed distributions with infinite variance~\cite{cui2022anomalous}. These results emphasize the importance of the statistical properties of the random potential in determining localization characteristics.
\begin{figure}
    \centering
    \includegraphics[width=1.0\linewidth]{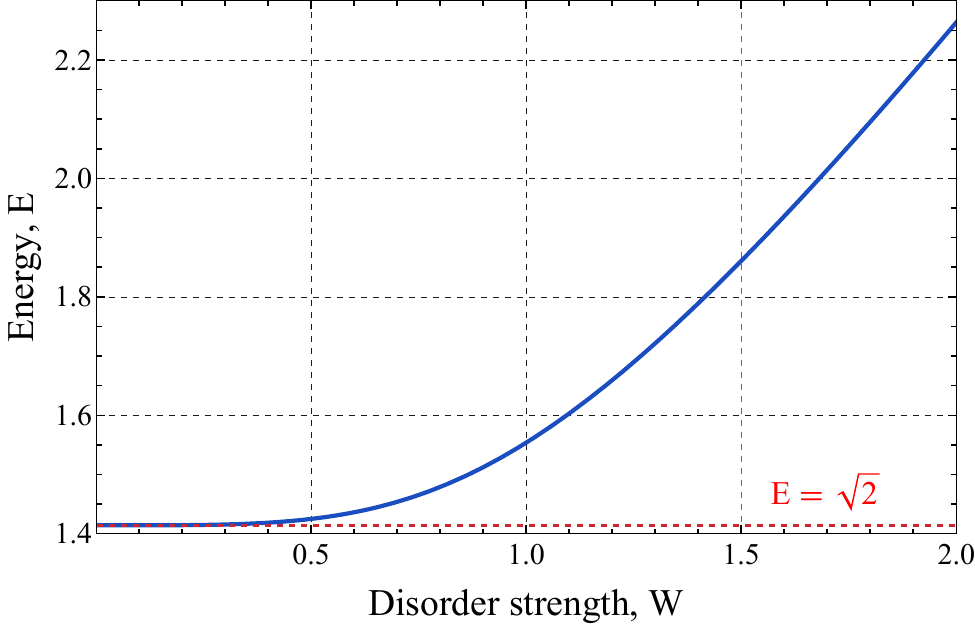}
    \caption{The blue curve shows the positive-energy solvable trajectory $E_*(W)=\sqrt{1+\sqrt{1+W^4}}$ along which the stationary Riccati measure is known exactly, while the red horizontal line marks the clean commensurate value $E=\sqrt{2}$. In the weak-disorder limit, $E_*(W)\to\sqrt{2}$. The negative-energy trajectory is obtained by reflection with respect to $E=0$.}
    \label{fig:Energy_W}
\end{figure}
Nevertheless, most analytical approaches rely on weak-disorder expansions or numerical solutions of the stationary transfer equation. An important exception is the Lloyd model with Cauchy-distributed on-site energies, which admits an exact analytical treatment~\cite{lloyd1969exactly,Ishii,thouless1972relation, Titov}.  This model has also provided a basis for exact studies of fluctuations of the Lyapunov exponent~\cite{deych2001single}. Further examples of analytically solvable disordered systems have been obtained through explicit invariant measures for products of random matrices~\cite{marklof2008explicit,comtet2010products}. However, to the best of our knowledge, exact expressions for the Lyapunov exponent remain restricted to the mentioned special cases. Identifying additional disorder distributions that permit exact calculations remains an interesting problem and can provide further insight into Anderson localization.

In this work, we consider a one-dimensional Anderson model with a specially constructed symmetric, finite-variance distribution of on-site energies, specified by the probability density $Q_W(\epsilon)$. Using the Riccati representation of the Schrödinger equation, we show that the corresponding stochastic recursion admits an exact stationary probability measure expressed as a mixture of Cauchy distributions along two energy--disorder trajectories, $E=\pm E_*(W)$ (the positive-energy branch is shown in Fig.~\ref{fig:Energy_W}). This construction allows us to obtain closed-form expressions for the localization length at finite disorder strength. We further investigate its energy dependence in the vicinity of the exactly solvable trajectories and derive the density of states and the energy derivative of the Lyapunov exponent along these trajectories. Our results provide a nonperturbative example of Anderson localization and extend the class of disorder models admitting an exact analytical treatment of some relevant quantities.

We also obtain the full gradient of the Lyapunov exponent and show that the solvable trajectories correspond to constant integrated density of states. A Fourier-based approach to investigate the energy dependence of the Lyapunov exponent beyond the linear order is also developed.

The paper is organized as follows. In Sec.~II, we introduce the model and derive the exact stationary Riccati measure. In Sec.~III, we obtain the exact expressions for the Lyapunov exponent, its gradient in the energy--disorder plane, the density of states, and the integrated density of states. In Sec.~IV, we discuss the limiting regimes, present the numerical verification of the exact results, and consider possible experimental realizations of the model. Our conclusions and perspectives for further studies are presented in Sec.~V. Appendix~A provides the details of an auxiliary integral calculation, while Appendix~B develops a Fourier-based approach to calculating the first-order correction to the stationary measure and the second-order energy correction to the Lyapunov exponent. Also we examine the accuracy of the semi-analytical quadratic approximation by comparing it with the energy dependence of the Lyapunov exponent obtained from direct transfer-matrix simulations.

\section{Model and exact invariant measure} \label{sec:ExactMeasure}
We consider the one-dimensional Anderson model with uncorrelated on-site disorder:
\begin{equation}
    \psi_{n+1} + \psi_{n-1} + \epsilon_n \psi_n = E \psi_n,
    \label{SE}
\end{equation}
where the on-site energies $\epsilon_n$ are independent and identically distributed random variables drawn from a distribution with the probability density $Q_W(\epsilon)$
\begin{equation}
    Q_W(\epsilon) = \frac{1}{4B} \left[ \operatorname{sech}\left(\frac{\pi(\epsilon-A)}{2B}\right) + \operatorname{sech} \left(\frac{\pi(\epsilon+A)}{2B}\right)\right].
\end{equation}
The distribution is centered and has a finite variance:
\begin{equation}
    \mathbb{E}[\epsilon_n] = 0,   \qquad \mathbb{E}[\epsilon_n^2] = A^2 + B^2 = W^2.
\end{equation}
At this stage, the parameters $A$ and $B$ are independent and $W$ characterizes the overall disorder strength. However, below we show that the requirement of an exact invariant measure imposes an additional relation between $A$ and $B$, thereby selecting a one-parameter exactly solvable subfamily of disorder distributions. Since $Q_W(\epsilon)$ has exponentially decaying tails, all moments of the distribution are finite.

We introduce the hyperbolic secant probability density function:
\begin{equation}
    q(\epsilon) = \frac{1}{2B} \operatorname{sech}\left(\frac{\pi\epsilon}{2B} \right).
\end{equation}
The corresponding characteristic function is
\begin{equation}
    \widehat{q}_B(t)= \mathbb{E}[e^{i\epsilon t}]=\operatorname{sech}(Bt).
\end{equation}

The probability density of the on-site energies can be written as the symmetric mixture:
\begin{equation}
    Q_W(\epsilon) = \frac12 q(\epsilon-A) + \frac12 q(\epsilon+A).
\end{equation}
Thus, the characteristic function of $Q_W(\epsilon)$ has the following form:
\begin{equation}
    \widehat{Q}_W(t) = \cos(A t) \operatorname{sech}(Bt).
\end{equation}

The particular form of the characteristic function admits a useful probabilistic decomposition. Indeed, $\widehat{Q}_W(t)$ can be written as a product of the characteristic functions of two independent random variables. Thus, we can represent the on-site disorder as:
\begin{equation}
    \epsilon_n=\eta_n+A \sigma_n,
\end{equation}
where $\sigma_n$ are independent random variables taking the values $\pm1$ with equal probability $\mathbb{P}(\sigma_n=+1) = \mathbb{P}(\sigma_n=-1) = 1/2$ and $\eta_n$ are independent random variables distributed as $\eta_n \sim q$.

The characteristic functions of these two families of random variables are:
\begin{equation}
    \mathbb{E}\left[e^{i t A \sigma_n}\right] = \cos(A t), \qquad \mathbb{E}\left[e^{i t \eta_n}\right] = \operatorname{sech}(B t),
\end{equation}
and hence
\begin{multline}
    \mathbb{E}\left[e^{it\epsilon_n}\right] = \mathbb{E}\left[e^{i t \eta_n}\right] \mathbb{E}\left[e^{i t A \sigma_n}\right] = \\ = \cos(A t)\operatorname{sech}(B t) = \widehat{Q}_W(t).
\end{multline}

We next rewrite Eq.(\ref{SE}) introducing the Riccati variable $Z_n = \psi_n/\psi_{n+1}$ and obtain the following stochastic recursion:
\begin{equation} 
    Z_{n+1} = \frac{1}{E-\epsilon_{n+1}-Z_n}.
    \label{recursion}
\end{equation}
The Lyapunov exponent thus is defined as follows:
\begin{equation}
    \gamma(E, W)=-\lim_{N\rightarrow\infty}\frac{1}{N}\sum_{n=1}^{N}\ln|Z_n|.
\end{equation}

The probability distribution of $Z_n$, denoted by $P_n(z)$, satisfies the transfer integral equation:
\begin{equation}
    P_n(z)=\frac{1}{z^2} \int \mathrm{d}z' Q_W\left(E-z'-\frac{1}{z} \right) P_{n-1} (z').
\end{equation}
The stationary distribution is a fixed point of this equation and we have: $P_{n}(z)=P_{n-1}(z) = P_*(z)$ as $n\to \infty$.
One can write the following equation for the characteristic function of $P_*(z)$:
\begin{equation}
   \widehat{P}_{\text{inv}}(t)=e^{itE}\widehat{Q}_W(-t)\widehat{P}(-t),
   \label{invEq}
\end{equation}
where $\widehat{P}_{\text{inv}}(t)=\mathbb{E}[e^{i\frac{t}{z}}].$
The presence of the hyperbolic secant function in the characteristic function of the disorder motivates the following ansatz:
\begin{eqnarray}\label{eq:P_star_anzats}
        \widehat{P}(t)=e^{i\mu t-g|t|}\cosh(Bt)= \nonumber \\
    =\frac12\left[ e^{i\mu t-(g+B)|t|}+e^{i\mu t-(g-B)|t|}\right],
    \quad g>B.
\end{eqnarray}

Since $g>B$, both $g+B$ and $g-B$ are positive. Each term in brackets is therefore the characteristic function of a Cauchy probability distribution function with location $\mu$ and scale $g \pm B$. Hence, Eq.\eqref{eq:P_star_anzats}, being their combination with equal weights, is a valid characteristic function.

Thus, $\widehat{P}(t)$ is indeed the characteristic function of the normalized density
\begin{equation}
    P_*(z)=\frac12C_{\mu,g-B}(z)+\frac12C_{\mu,g+B}(z),
    \label{Pstar}
\end{equation}
where $C_{\mu,a}$ is the Cauchy distribution function 
\begin{equation}
    C_{\mu,a}(z)=\frac{1}{\pi}\frac{a}{(z-\mu)^2+a^2}.
\end{equation}
Substituting the characteristic functions into the right-hand side of Eq.~(\ref{invEq}) cancels the hyperbolic factors and one obtains the following expression:
\begin{eqnarray}
    e^{itE}\widehat{Q}_W(-t)\widehat{P}(-t)=e^{it(E-\mu)-g|t|}\cos(At)= \nonumber \\
    =\frac12\left[e^{it(E-\mu-A)-g|t|}+e^{it(E-\mu+A)-g|t|}\right].
    \label{RHS}
\end{eqnarray}
We next evaluate the left-hand side of Eq.(\ref{invEq}):
\begin{eqnarray}\label{eq:fourier_inv_measure}
    \widehat{P}_{\text{inv}}(t)=\int_\mathbb{R}e^{it/z}P_*(z)dz= \nonumber\\ 
    =\frac12\left[e^{\frac{i\mu t - (g-B)|t|}{\mu^2+(g-B)^2}}+e^{\frac{i\mu t - (g+B)|t|}{\mu^2+(g+B)^2}}\right].
    \label{LHS}
   % e^{it(E-\mu)}
\end{eqnarray}
The integral is evaluated in Appendix A. From the expression for the right-hand side given by Eq.~(\ref{RHS}) one immediately obtains the condition of the equality for the decay coefficients in the exponents of the left-hand side - Eq.(\ref{LHS}):
\begin{equation}
    \frac{g-B}{\mu^2+(g-B)^2}=\frac{g+B}{\mu^2+(g+B)^2},
\end{equation}
which leads to the following condition 
\begin{equation}
\mu^2=g^2-B^2,
\label{CondMu}
\end{equation}
 and one obtains $\frac{1}{2g}$ for both decay coefficients. For the phases one obtains $\frac{1}{2\mu}\mp\frac{B}{2g\mu}$, which leads to 
 \begin{equation}
     \widehat{P}_{\text{inv}}(t)=\cos\left(\frac{Bt}{2g\mu}\right)\operatorname{exp}\left({i\frac{t}{2\mu}-\frac{|t|}{2g}}\right).
 \end{equation}
 For positive-energy branch $\mu>0$, matching the arguments, and using Eq.(\ref{CondMu}) leads to the following set of conditions:
\begin{eqnarray}
 g^2=\frac12,\quad
 \mu^2=\frac12-B^2,\quad
 A^2=\frac{B^2}{1-2B^2},\nonumber \\ \quad
 E=\mu+\frac{1}{2\mu},\qquad 0<B<\frac1{\sqrt2}.
 \label{FinalCond}
\end{eqnarray}
Under this set of conditions Eq.(\ref{invEq}) is satisfied for all $t$, which proves invariance of the $P_*(z)$ under the recursion~(\ref{recursion}).
 We next express these conditions by the disorder strength $W$. The variance of the disorder distribution is $W^2=A^2+B^2$. We then introduce $\Delta(W)=\sqrt{1+W^4}$ and reexpress Eq.~\eqref{FinalCond} 
\begin{eqnarray}
 A^2=\frac{W^2+\Delta-1}{2},\qquad
 B^2=\frac{W^2-\Delta+1}{2},\nonumber \\ 
 \mu^2=\frac{\Delta-W^2}{2},\qquad g=\frac1{\sqrt2}.
\end{eqnarray}
 
The positive-energy solvable trajectory is defined as follows:
\begin{equation}
 E_*(W)=\sqrt{1+\sqrt{1+W^4}}. 
\end{equation}

For every finite $W>0$, one has $g>B$ and Eq.~\eqref{Pstar} is a valid invariant density. The symmetry of the disorder distribution yields a second solvable trajectory, $E=-E_*(W)$, whose stationary density is obtained by replacing $\mu$ with $-\mu$ in Eq.~\eqref{Pstar}.

Throughout the paper, unless otherwise stated, we focus on the positive-energy trajectory $E=E_*(W)$. The corresponding results for the negative-energy trajectory $E=-E_*(W)$ follow from the symmetry of the model.

For any $W>0$, the disorder distribution is well-defined function on $\mathbb R$ and satisfies the logarithmic moment condition. The associated transfer-matrix group is noncompact and strongly irreducible. By Furstenberg's theorem~\cite{furstenberg1963noncommuting}, the stationary measure is unique. Therefore, the invariant density \eqref{Pstar} coincides with the stationary Riccati density governing the Lyapunov exponent.
  
Thus, we obtain the exact stationary Riccati measure $P_*(z)$ for the disorder distribution $Q_W$ along both solvable trajectories $E=\pm E_*(W)$.

\section{Exact localization and spectral characteristics}

\subsection{Lyapunov exponent along the solvable trajectories}

The exact stationary density $P_*(z)$ allows us to evaluate the Lyapunov exponent along the trajectory $E_*(W)$:
\begin{equation}
    \gamma_* = - \mathbb{E} [\ln\left|Z\right|].
\end{equation}
Using the following relation for the Cauchy distribution:
\begin{equation}
    \int_\mathbb{R} C_{c, a} (z) \ln|z| \mathrm{d} z = \frac{1}{2} \ln(c^2 + a^2),
\end{equation}
we obtain:
\begin{equation}\label{eq:gamma_star}
      \gamma_*(W) =  \frac{1}{4} \operatorname{arsinh}(W^2) .
\end{equation}

Owing to the symmetry of the disorder distribution, $\gamma(-E,W)=\gamma(E,W)$, and hence Eq.~\eqref{eq:gamma_star} gives the exact Lyapunov exponent along both solvable trajectories,
\begin{equation}
    \gamma(\pm E_*(W),W)=\gamma_*(W).
\end{equation}
The corresponding localization length is $\xi_*(W)=1/\gamma_*(W)$.

The exact expression \eqref{eq:gamma_star} describes the crossover from the quadratic disorder dependence of the Lyapunov exponent in the weak-disorder regime to its logarithmic growth at strong disorder,
\begin{equation}
    \gamma_*(W)\sim \begin{cases}
        \dfrac{W^2}{4} \qquad &W\to 0 \\
        \dfrac{1}{2}\ln W + \frac{1}{4}\ln 2+O(W^{-4}), \qquad &W\to\infty
    \end{cases}.
\end{equation}
Thus, the present model provides a nonperturbative description of localization along the solvable trajectories in both limiting regimes.

\subsection{Lyapunov exponent near the exactly solvable trajectory}

We now investigate the energy dependence of the Lyapunov exponent in the vicinity of the positive-energy solvable trajectory $E=E_*(W)$. Throughout this analysis, the disorder strength $W$ is fixed, so that the disorder distribution $Q_W$ and its parameters $A(W)$ and $B(W)$ remain unchanged. At a fixed $W>0$, the characteristic function of the disorder distribution and its first derivative decay exponentially,
\begin{equation}
    \widehat Q_W^{(j)}(t)=O(e^{-B|t|}), \qquad j=0,1.
\end{equation}
Thus, the regularity conditions established by Klein and Speis~\cite{klein1990regularity} are satisfied, justifying the energy expansion of the stationary Riccati density in the vicinity of $E_*(W)$,
\begin{equation}
    \begin{split}
        \quad P_E(z) = P_*(z) + \delta E \cdot P^{(1)}(z) + O( \delta E^2  ),
    \end{split}
\end{equation}
where
\begin{equation}
    P^{(1)}(z)= \left.\frac{\partial P_E(z)}{\partial E}\right|_{E=E_*}, \qquad \delta E=E-E_*(W).
\end{equation}
The normalization of the stationary density implies
\begin{equation}
    \int P_*(z)\mathrm{d}z = 1, \quad \int P^{(1)}(z)\mathrm{d}z = 0.
\end{equation}
For $\gamma = - \int P_E(z) \ln\left|z\right| \mathrm{d}z$ we obtain:
\begin{equation}\label{eq:gamma_expansion}
    \begin{split}
        \gamma &= \gamma_* + \delta E \cdot \gamma_1 +  O(\delta E^2) \\
        \gamma_1 &= - \int P^{(1)}(z) \ln\left|z\right| \mathrm{d}z, \\ 
    \end{split}
\end{equation}
with
\begin{equation}
    \gamma_1 = \partial_E\gamma|_{E_*}.
\end{equation}

However, the coefficient $\gamma_1$ can be obtained without calculating the first-order correction to the invariant measure. We next exploit the Thouless formula~\cite{thouless1972relation}:
\begin{equation}
    \gamma=\int \bar{\nu}(E')\ln|E-E'| dE',
\end{equation}
where $\bar\nu(E)$ is the disorder-averaged density of states.

Differentiating the expression above, one obtains:
\begin{eqnarray}
    \partial_E\gamma(E)= \mathbf{P.V.}\int_\mathbb{R}\frac{\bar\nu(E')}{E-E'}dE'.
\end{eqnarray}

On the other hand, for the averaged local Green function one has:
\begin{equation}\label{eq:averaged_resolvent}
     \overline{G^R_{0,0}} (E)=\lim_{\eta\rightarrow0^+} \mathbb E\!\left[\langle0|(E+i\eta-H)^{-1}|0\rangle\right].
\end{equation}
Due to the statistical translation invariance, one obtain the following:
\begin{eqnarray}
    \overline{G^R}(E)=\mathbf{P.V.}\int_\mathbb{R}\frac{\bar\nu(E')}{E-E'}dE'-i\pi\bar\nu(E).
\end{eqnarray}
This leads to the identity
\begin{equation}\label{eq:thouless_derivative}
    \gamma_1 = \left[\partial_E\gamma(E,W)\right]\big|_{E=E_*} = \operatorname{Re}\overline{G^R}(E_*).
\end{equation} 
 Thus, the problem of finding the first-order correction $\gamma_1$ reduces to finding the real part of the averaged $\overline{G^R}(E)$.

Removing site $0$ separates the chain into two statistically independent half-chains with the corresponding Hamiltonians $H_L$ and $H_R$. The Schur-complement identity therefore yields
\begin{equation}\label{eq:cavity_green}
    \overline{{G}^R }(E)=\lim_{\eta\rightarrow0^+} \mathbb E\!\left[ \frac{1}{E+i\eta-\epsilon-Z_L -Z_R } \right],
\end{equation}
where $Z_L$ and $Z_R$ are the boundary Green functions of the two half-chains, independent of each other and of the on-site potential $\epsilon$. These variables obey the same distributional recursion as the Riccati variable $Z_n$. At $E = E_*$ their stationary boundary-value distribution is therefore $P_*(z)$.
    For the denominator one obtains the following characteristic function:
    \begin{eqnarray}
      \hat{D}(t)=\frac{1}{4}\sum_{\sigma ,\tau=\pm 1} e^{id_\sigma t-c_\tau |t|},
    \end{eqnarray}
    where $d_\sigma=E_*-2\mu+\sigma A$ and $c_\tau=2g+\tau B$, which corresponds to an equally weighted mixture of four Cauchy densities.
    Based on this result, one finds the following expression  
\begin{equation}
    \overline{G^R}(E_*) = \frac14\sum_{\sigma,\tau=\pm1} \frac{1}{E_*-2\mu+\sigma A+i(2g+\tau B)}.
 \label{eq:green_four_terms}
\end{equation}
The retarded boundary value is taken after disorder averaging.
Simplifying this equation gives:
\begin{equation}\label{eq:green_closed}
    \overline{G^R} (E_*)= \frac{\sqrt{\Delta-1}-i\sqrt{2}(3\Delta-2)}{9\Delta-7}.
\end{equation}

Taking the real part we obtain the exact linear-response coefficient:
\begin{equation}\label{eq:gamma1_exact}
    \gamma_1  = \frac{\sqrt{\Delta -1}}{9\Delta -7}.
\end{equation}
\begin{figure*}[t]
    \centering
    \includegraphics[width=1.0\textwidth]{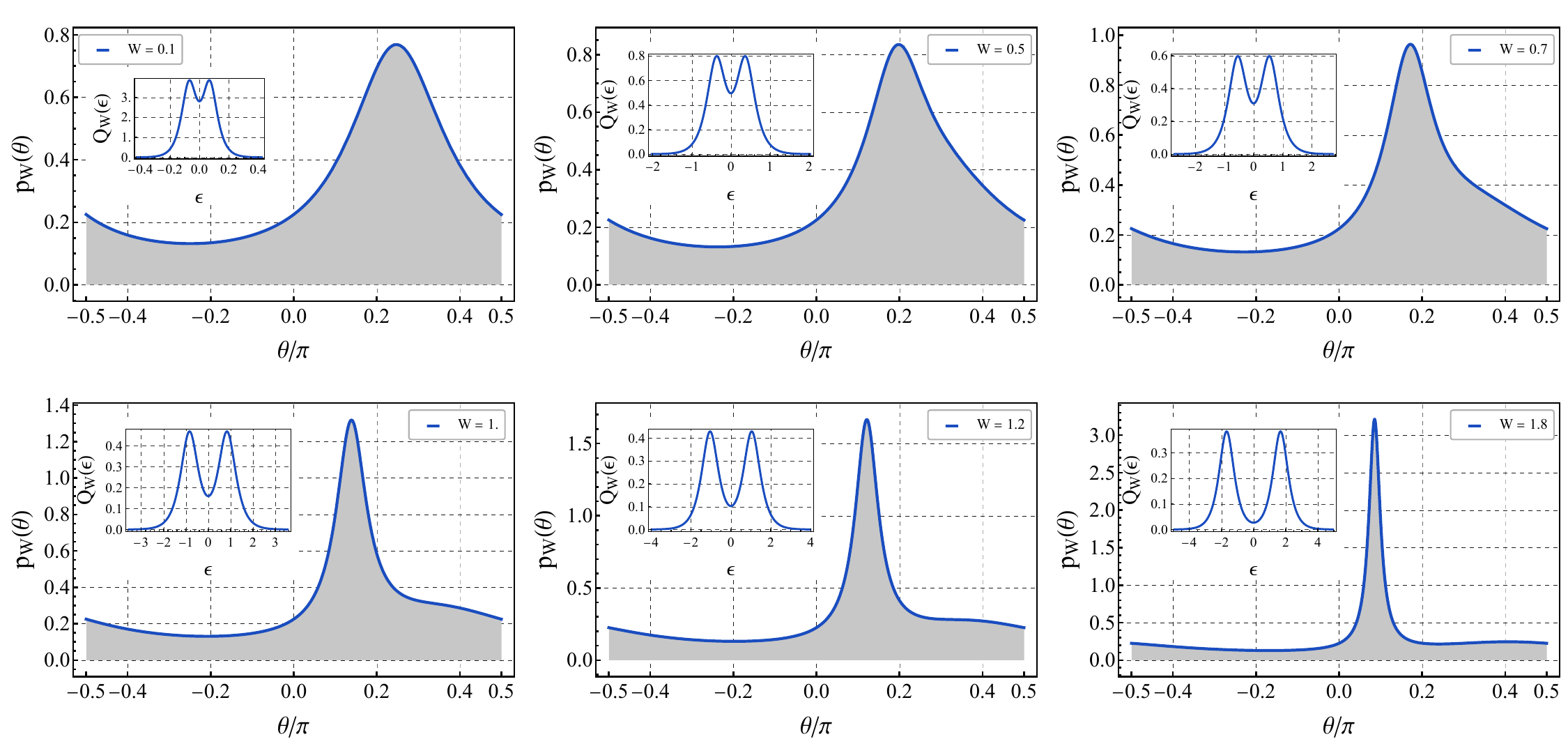}
    \caption{Comparison of the exact stationary Riccati density with numerical results along the positive-energy solvable trajectory for different disorder strengths $W$. The shaded histograms represent the probability density of the angular Riccati variable $\theta_n=\arctan Z_n$, obtained from $L=10^8$ independent disorder realizations after $N=5\times10^3$ iterations of the recursion, starting from $Z_0=1$. The solid blue curves show the exact stationary density $p_W(\theta)=P_*(\tan\theta)\sec^2\theta$. The insets show the corresponding on-site disorder distributions $Q_W(\epsilon)$.}
    \label{fig:PW_all_W}
\end{figure*}
Its weak- and strong-disorder limits are:
\begin{equation}
    \gamma_1(W)\sim \begin{cases}
    W^2/(2\sqrt{2}), & W\to0,\\[2pt]
    1/(9W), & W\to\infty.
 \end{cases}
\end{equation}
  
The leading weak-disorder term coincides with the energy derivative of the Lyapunov exponent obtained by the standard perturbative result~\cite{derrida1984lyapounov}:
\begin{equation}
    \gamma_{\text{Born}}(E) = \frac{W^2}{2(4-E^2)},
\end{equation}
and
\begin{equation}
    \partial_E\gamma_{\text{Born}}(E) \Big|_{E=\sqrt{2}} = \frac{W^2}{2\sqrt{2}},
\end{equation}
since $E_*(W)\to\sqrt{2}$ if $W \to 0$.

Returning to the averaged Green function and taking its imaginary part also yields the averaged density of states along the solvable trajectory:
\begin{equation}
    \overline{\nu}(E_*(W)) = -\frac{1}{\pi} \operatorname{Im} \overline{G^R} (E_*, W)= \frac{\sqrt{2}(3\Delta - 2)}{\pi(9\Delta - 7)}.
\end{equation}

For the negative-energy trajectory, the corresponding results follow from the symmetry relations $\gamma(-E,W)=\gamma(E,W)$ and $\overline{\nu}(-E,W)=\overline{\nu}(E,W)$.

To extend the energy expansion of the Lyapunov exponent beyond the linear order, in Appendix~B we develop a Fourier-based approach to calculating the first-order correction to the stationary Riccati density and the second-order coefficient $\gamma_2(W)$. The accuracy of the resulting quadratic approximation is examined by comparison with direct transfer-matrix simulations.

\subsection{Gradient of the Lyapunov exponent}

The exact expressions for $\gamma_*(W)$ and $\gamma_1(W)$ also allow us to determine the derivative of the Lyapunov exponent with respect to the disorder strength at fixed energy. Indeed, along the positive-energy solvable trajectory, we have
\begin{equation}
    \gamma(E_*(W),W)=\gamma_*(W).
\end{equation}
Differentiating this relation with respect to $W$, we obtain
\begin{equation}
    \frac{d\gamma_*}{dW} = \left.\frac{\partial\gamma}{\partial E}\right|_{E=E_*} \frac{dE_*}{dW} + \left.\frac{\partial\gamma}{\partial W}\right|_{E=E_*}.
\end{equation}
Since the energy derivative of the Lyapunov exponent along this trajectory is given by $\gamma_1(W)$, it follows that
\begin{equation}\label{eq:gamma_W_derivative_1}
    \left.\frac{\partial\gamma}{\partial W}\right|_{E=E_*} = \frac{d\gamma_*}{dW}-\gamma_1(W)\frac{dE_*}{dW}.
\end{equation}
Using the exact expressions for $E_*(W)$ and $\gamma_*(W)$, we find
\begin{equation}\label{eq:gamma_W_derivative}
    \frac{dE_*}{dW} = \frac{W^3}{\Delta\sqrt{1+\Delta}}, \qquad \frac{d\gamma_*}{dW} = \frac{W}{2\Delta}.
\end{equation}
Substituting these expressions, together with the exact result for $\gamma_1(W)$, into Eq.~\eqref{eq:gamma_W_derivative_1} and using the identity $W^4=(\Delta-1)(\Delta+1)$, we arrive at
\begin{equation}
    \left.\frac{\partial\gamma}{\partial W}\right|_{E=E_*} = \frac{W(7\Delta-5)}{2\Delta(9\Delta-7)}.
    \label{eq:gamma_W_exact}
\end{equation}
Note that this expression describes the variation of the Lyapunov exponent with disorder strength at fixed energy, rather than its variation along the solvable trajectory.

It follows from Eq.~\eqref{eq:gamma_W_derivative} that the derivative of the Lyapunov exponent with respect to the disorder strength at fixed energy is positive along both solvable trajectories for any $W>0$. Thus, a small increase in the disorder strength enhances localization at the corresponding fixed energy.

In contrast, the energy derivative $\gamma_1(W)$ along the positive-energy trajectory exhibits a nonmonotonic dependence on the disorder strength. It reaches its maximum
\begin{equation}
    \gamma_{1,\max}=\frac{1}{6\sqrt{2}}
\end{equation}
at $W=(40/81)^{1/4}\simeq 0.8383$. Hence, the absolute sensitivity of the Lyapunov exponent to an energy displacement is largest at an intermediate disorder strength.

It is also instructive to consider the relative variation of the Lyapunov exponent with energy. Using Eqs.~\eqref{eq:gamma_star} and \eqref{eq:gamma1_exact}, we obtain
\begin{equation}
    \frac{\gamma_1(W)}{\gamma_*(W)}
    \sim
    \begin{cases}
        \sqrt{2}, & W\to 0,\\
        \dfrac{2}{9W\ln W}, & W\to\infty.
    \end{cases}
\end{equation}
Since
\begin{equation}
    \left.\frac{\partial\ln\xi}{\partial E}\right|_{E=E_*}=-\frac{\gamma_1(W)}{\gamma_*(W)},
\end{equation}
the relative sensitivity of the localization length to small variations in energy vanishes in the strong-disorder limit.

Owing to the symmetry of the disorder distribution, the Lyapunov exponent satisfies $\gamma(-E,W)=\gamma(E,W)$. Consequently, its energy derivative is odd in $E$, whereas its derivative with respect to $W$ is even in $E$. The gradient of the Lyapunov exponent in the $(E,W)$ plane along both solvable trajectories is therefore given by
\begin{equation}
    \left.\nabla_{(E,W)}\gamma\right|_{E=\pm E_*}
    =
    \begin{pmatrix}
        \displaystyle
        \pm\frac{\sqrt{\Delta-1}}{9\Delta-7}
        \\[8pt]
        \displaystyle
        \frac{W(7\Delta-5)}{2\Delta(9\Delta-7)}
    \end{pmatrix}.
    \label{eq:gamma_gradient}
\end{equation}
Thus, for small independent variations of the energy and disorder strength around either solvable trajectory, the Lyapunov exponent can be expanded as
\begin{equation}
    \begin{split}
        &\gamma(\pm E_*(W)+\delta E,W+\delta W)
        \\
        &\quad =
        \frac{1}{4}\operatorname{arsinh}(W^2)
        \pm\frac{\sqrt{\Delta-1}}{9\Delta-7}\delta E
        \\
        &\qquad\quad
        +\frac{W(7\Delta-5)}{2\Delta(9\Delta-7)}\delta W
        +O\left(\sqrt{(\delta E)^2+(\delta W)^2}\right).
    \end{split}
    \label{eq:gamma_local_expansion}
\end{equation}

Although the exact expression for the Lyapunov exponent is restricted to the solvable trajectories, the above result determines its variation to linear order in an arbitrary direction in the energy--disorder plane.

%Remarkably, the exactly solvable trajectory also corresponds to a constant integrated density of states. Using the node-counting representation of the integrated density of states and the exact stationary Riccati density, we obtain $\mathcal N(E_*(W),W)=3/4$ for all $W>0$. By symmetry, the negative-energy branch corresponds to $\mathcal N(-E_*(W),W)=1/4$. Thus, the two solvable trajectories can be interpreted as contours of constant spectral filling.

\subsection{Integrated density of states}

We next study the integrated density of states (IDOS) along the solvable trajectories, defined as
\begin{equation}
    \mathcal{N}(E,W) = \int_{-\infty}^{E}\overline{\nu}(E',W)\,dE'.
\end{equation}
The IDOS can be expressed in terms of the stationary Riccati density using the Sturm sequence method. Let $H_n$ be the Hamiltonian of a finite chain of $n$ sites with open boundary conditions, and let
\begin{equation}
    D_n(E)=\det(EI_n-H_n),
\end{equation}
where $I_n$ is the identity matrix of size $n$. Owing to the tridiagonal structure of the Hamiltonian, the determinants satisfy the recurrence relation
\begin{equation}
    D_n(E)=(E-\epsilon_n)D_{n-1}(E)-D_{n-2}(E),
\end{equation}
with $D_0=1$ and $D_1=E-\epsilon_1$. Introducing the ratio
\begin{equation}
    Z_n=\frac{D_{n-1}(E)}{D_n(E)},
\end{equation}
we recover the Riccati recursion~\eqref{recursion} with the initial condition $Z_0=0$. According to the Sturm oscillation theorem~\cite{albrecht2009sturm,teschl1996oscillation}, the number of sign changes in the sequence $\{D_n(E)\}_{n=0}^{N}$ equals the number of eigenvalues of $H_N$ above energy $E$. Since a sign change between two consecutive determinants corresponds to $Z_n<0$, the fraction of eigenvalues below energy $E$ is given by the fraction of positive values of the Riccati variable. In the thermodynamic limit, the ergodicity of the Riccati process yields,
\begin{equation}\label{eq:IDOS_riccati}
    \mathcal{N}(E,W) = \lim_{N\to\infty}\frac{1}{N} \sum_{n=1}^{N}\mathbf{1}_{\{Z_n>0\}} = \int_0^\infty P_E(z)\,dz.
\end{equation}
We now evaluate the IDOS along the exactly solvable trajectories using the stationary density \eqref{Pstar}. For a Cauchy density with location parameter $\mu$ and scale parameter $a>0$, one has
\begin{equation}
    \int_0^\infty C_{\mu,a}(z)\,dz=\frac{1}{2}+\frac{1}{\pi}\arctan\frac{\mu}{a}.
\end{equation}
Substituting the exact stationary density into Eq.~\eqref{eq:IDOS_riccati}, we obtain for the positive-energy branch
\begin{equation}
    \begin{split}
        \mathcal{N}(E_*(W),W) = \frac{1}{2}+\frac{1}{2\pi}
        \bigg[
        &\arctan\frac{\mu}{g-B}\\
        &+\arctan\frac{\mu}{g+B}
        \bigg].
    \end{split}
\end{equation}
The condition $\mu^2=g^2-B^2$, which follows from the
invariance of the Riccati density, implies
\begin{equation}
    \frac{\mu}{g-B}\frac{\mu}{g+B}=1.
\end{equation}
Since $\mu>0$ and $g>B$, the two arguments of the inverse
tangent functions are positive and mutually reciprocal.
Using the identity
$\arctan x+\arctan(1/x)=\pi/2$ for $x>0$, we find
\begin{equation}
    \mathcal{N}(E_*(W),W)=\frac{3}{4}.
\end{equation}

For the negative-energy branch, the stationary density is
obtained by replacing $\mu$ with $-\mu$. Since the inverse
tangent is an odd function, this gives
\begin{equation}
    \mathcal{N}(-E_*(W),W)=\frac{1}{4}.
\end{equation}

Thus, for any finite disorder strength $W>0$, the two exactly solvable energy--disorder trajectories are contours of constant integrated density of states:
\begin{equation}
    \mathcal{N}(\pm E_*(W),W)=\frac{1}{2}\pm\frac{1}{4}.
    \label{eq:IDOS_exact}
\end{equation}
In the weak-disorder limit, these trajectories approach the commensurate energies $E=\pm\sqrt{2}$ of the clean system, corresponding to spectral fillings of $3/4$ and $1/4$, respectively. These fillings remain unchanged as the disorder strength increases, even when the solvable energies lie outside the energy band of the clean system. The exactly solvable trajectories can therefore be interpreted as the energies corresponding to quarter and three-quarter filling of the disordered system.

\section{Discussion}

\subsection{Weak and strong limits}

For the positive-energy solvable trajectory, in the weak-disorder limit $W \to 0$, we obtain:
\begin{equation}
    E_*(W) = \sqrt{2} + \frac{\sqrt{2}}{8} W^4 + O(W^8).
\end{equation}
Thus, $E_*(W \to 0) \to \sqrt{2}$, so that the solvable trajectory approaches the commensurate point $E = \sqrt{2}$ with $k = \pi/4$. Commensurate energies $E = 2 \cos(\pi p/q)$ are known to be exceptional points of the weak-disorder expansion of the one-dimensional Anderson model. The band-center Kappus-Wegner anomaly, corresponding to $k = \pi/2$, is the most prominent example~\cite{kappus1981anomaly}, while related higher-order anomalies occur at other rational values of $k/\pi$~\cite{derrida1984lyapounov}.

In the present model, the exact result
\begin{equation}
    \gamma_*(W) = \frac{1}{4} \operatorname{arsinh}(W^2) = \frac{W^2}{4} -\frac{W^6}{24} + O(W^{10})
\end{equation}
reproduces the conventional leading-order perturbative result:
\begin{equation}
    \gamma_{\text{Born}} (\sqrt{2}) = \frac{W^2}{4}.
\end{equation}
Thus, the commensurability of the limiting point does not modify the coefficient of the dominant term $O(W^2)$ along the exactly solvable trajectory. Possible resonant effects associated with $k = \pi/4$ may appear in higher orders of $W$. 

\subsection{Verification of the exact results}

All numerical calculations presented in this section are performed for the positive-energy solvable trajectory $E=E_*(W)$. To validate the analytical stationary distribution, we generated $L = 10^8$ independent trajectories (independent chains) of the Riccati variables, each of them comprising $N=5\cdot10^3$ iterations starting from $Z_0=1$. All trajectories were initialized with $Z_0=1$, corresponding to equal nonzero wavefunction amplitudes at the two initial sites. The same deterministic initial condition was used for all disorder realizations. Each trajectory evolved according to
\begin{eqnarray}
    Z_{n+1} = \frac{1}{E_*(W)-\epsilon_{n+1}-Z_n}, 
\end{eqnarray}
where the on-site energies $\epsilon_n$ were independently drawn from the paired-sech distribution $Q_W(\epsilon)$. The chosen values of the disorder strength in the numerical simulation were $W=[0.1, 0.5, 0.7, 1, 1.2, 1.8]$. 
Since the stationary distributions $P_*(z)$ has heavy tails, we performed the comparison
using the phase variable
\begin{equation}
    \theta_n=\arctan Z_n, \quad \theta_n\in(-\pi/2,\pi/2).
\end{equation}
In Fig.\ref{fig:PW_all_W} the normalized histograms of the phases (with the gray shaded bins) are compared with the
analytical density
\begin{equation}
    p_W(\theta)=P_*(\tan \theta)\sec^2 \theta,
\end{equation}
 (blue solid lines) whereas in the insets we show probability density functions $Q(\epsilon)$ for the given disorder strength $W$.  The numerical experiment results agree with the analytical results.
\begin{figure*}[t]
    \centering
    \includegraphics[width=1.0\textwidth]{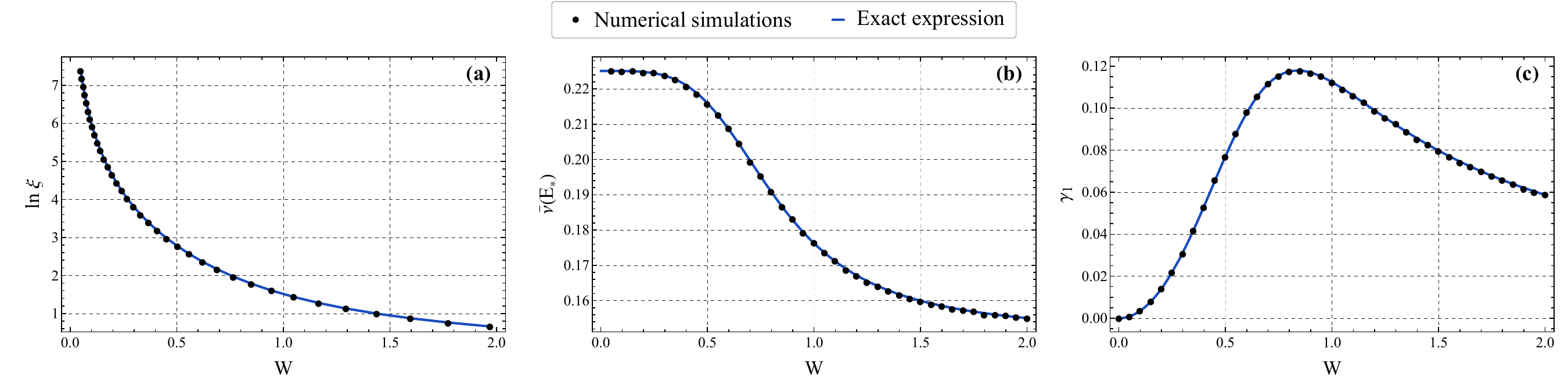}
    \caption{Localization and spectral characteristics along the positive-energy solvable trajectory $E_*(W)$ as functions of the disorder strength $W$. (a) Logarithm of the localization length $\ln\xi_*(W)$, obtained numerically using $N=10^8$ transfer-matrix iterations. (b) Disorder-averaged density of states $\overline{\nu}(E_*(W),W)$, calculated from a symmetric finite difference of the integrated density of states using a chain of $N=10^9$ sites and an energy displacement $\delta E=2\times10^{-3}$. (c) Linear-response coefficient $\gamma_1(W)=\left.\partial_E\gamma(E,W) \right|_{E=E_*(W)}$, calculated from a symmetric finite difference of the Lyapunov exponents at $E_*(W)\pm\delta E$ using $N=10^9$ iterations and $\delta E=10^{-2}$. The solid blue curves represent the exact analytical results, and the black dots denote the numerical results.}
    \label{fig:numerical_verification}
\end{figure*}
We also calculated the localization and spectral characteristics along the exact trajectory $E_*(W)$ using transfer-matrix method. The transfer-matrix representation of Eq.~\eqref{SE} is obtained by introducing the two-component vector for two consecutive sites:
\begin{equation}
    \Psi_n =
    \begin{pmatrix}
        \psi_n\\
        \psi_{n-1}
    \end{pmatrix}.
\end{equation}
The Schrödinger equation then can be written as follows:
\begin{equation}
    \Psi_{n+1} = T_n(E)\Psi_n, \qquad T_n(E) =
    \begin{pmatrix}
        E-\epsilon_n & -1\\
        1 & 0
    \end{pmatrix},
\end{equation}
where $T_n$ are transfer matrices.
After $N$ iterations, we obtain
\begin{eqnarray}
        \Psi_{N+1}=M_N(E)\Psi_1, \\ M_N(E)=T_N(E)T_{N-1}(E)\cdots T_1(E).
\end{eqnarray}
The Lyapunov exponent is then given by the asymptotic growth rate of the transfer-matrix product~\cite{Ishii},
\begin{equation}
    \gamma(E) = \lim_{N\to\infty} \frac{1}{N} \ln\left\|M_N(E)\Psi_1\right\|.
\end{equation}
For any fixed nonzero initial vector $\Psi_1$, the limit exists and coincides with the largest Lyapunov exponent.

The Lyapunov exponent was numerically obtained from the exponential growth rate of normalized products of the $2\times2$ transfer matrices using $N=10^8$ evolution steps. The localization length was then calculated as $\xi=1/\gamma$. 
In Fig.~\ref{fig:numerical_verification}(a) we present the results of our numerical simulation for $\ln \xi$ as a function of the disorder strength $W$ along the solvable trajectory $E_*(W)$.

We next calculated the density of states along the solvable trajectory. The integrated density of states was evaluated using the Sturm sequence method described in Sec.~III. The density of states was then obtained from the symmetric finite difference
\begin{equation}
    \overline{\nu}(E,W)\simeq \frac{\mathcal{N}(E+\delta E,W) - \mathcal{N}(E-\delta E,W)}{2\delta E}.
\end{equation}
The calculations were performed along a chain of
$N=10^9$ sites with $\delta E=2\times10^{-3}$.
The results are shown in Fig.~\ref{fig:numerical_verification}(b).

Finally, the linear-response coefficient $\gamma_1=\partial_E\gamma|_{E=E_*(W)}$ was determined from the central difference of the Lyapunov exponents at $E_*(W)\pm\delta E$, using $N=10^9$ steps, and $\delta E=10^{-2}$. The resulting numerical data are compared with the exact expressions in Fig.\ref{fig:numerical_verification}(c). The calculated results for all these three quantities show excellent agreement with the obtained exact expressions throughout the investigated disorder range.

While the localization length and the density of states decrease monotonically with increasing disorder strength along the solvable trajectory, the energy derivative of the Lyapunov exponent exhibits a maximum at an intermediate disorder strength, as shown in Fig.~\ref{fig:numerical_verification}(c).

\subsection{Experimental perspectives}

A promising platform for the experimental realization of the Anderson model with the generic on-site disorder is provided by ultracold polar molecules. As proposed theoretically, rotational states of these molecules can form a synthetic lattice, with microwave fields controlling the tunneling amplitudes and on-site energies~\cite{sundar2018synthetic,sundar2019strings,cornish2024quantum}. In particular, the disorder distribution introduced in this work could be engineered through appropriately chosen microwave detunings. This possibility is especially timely given a rapid experimental progress in the field, including long-lived rotational coherence, coherent control of multiple rotational states, and state-resolved detection of individual molecules~\cite{bao2023dipolar,gregory2024second,ruttley2024enhanced,ruttley2025long,hepworth2025long,mortlock2025multi,hepworth2026isolated}. Most recently, a synthetic lattice comprising eight rotational states has been experimentally realized, demonstrating coherent dynamics over hundreds of tunneling periods~\cite{raghuram2026probing}. These advances open a promising route towards experimental investigations of Anderson localization with non-Gaussian, finite-variance disorder probability distribution functions.

%and provide an opportunity to test our exact predictions for the Lyapunov exponent and density of states along the solvable energy–disorder trajectory.

 \section{Conclusions}

We have constructed a symmetric paired-sech distribution of on-site energies for which the stationary Riccati measure can be obtained exactly along two energy--disorder trajectories $E=\pm E_*(W)=\pm\sqrt{1+\sqrt{1+W^4}}$. The invariant density is an equally weighted mixture of two Cauchy densities, yielding the exact Lyapunov exponent along both trajectories. The on-site disorder has finite variance and exponentially decaying tails.

We also obtained exact expressions for the disorder-averaged local Green function along both solvable trajectories. Its real and imaginary parts determine the energy derivative of the Lyapunov exponent at a fixed disorder strength and the averaged density of states, respectively. This provides the leading response to an energy displacement away from either trajectory without explicitly calculating the first correction to the stationary measure.
We also obtained the full gradient of the Lyapunov exponent in the energy--disorder plane along the solvable trajectories. We found that the integrated density of states remains constant along these trajectories and corresponds to quarter and three-quarter spectral filling. Thus, the localization length at these spectral fillings is known exactly for any finite disorder strength.
Interestingly, in the weak-disorder limit, the solvable trajectories approach the commensurate energies $E=\pm\sqrt{2}$, while the Lyapunov exponent reproduces the leading Born result.

We also developed a Fourier-based approach to calculate the first-order correction to the stationary Riccati measure and obtained the second-order energy correction to the Lyapunov exponent. The resulting quadratic approximation describes the energy dependence of the Lyapunov exponent in the vicinity of the solvable trajectories with substantially improved accuracy compared with the linear approximation.

Numerical calculations based on Riccati iteration, transfer
matrices, and Sturm counting are in excellent agreement with these analytical predictions.
The construction provides exact localization and spectral
benchmarks for a family of finite-variance disorder distributions. Obtaining higher-order corrections in the energy displacement and determining normalized wavefunction statistics remain open problems. Our preliminary results also show that similar approach can be applied to the Anderson model in Cayley tree with slight modifications. We leave this problem for future studies.

The approach developed in this work also suggests a systematic way of searching for other disorder distributions admitting exact analytical treatment. Rather than prescribing the distribution of on-site energies, one may start from an ansatz for the stationary Riccati density in the form of a finite mixture of Cauchy distributions and use Eq~\eqref{invEq} to reconstruct the corresponding characteristic function of the disorder distribution. Provided that the resulting function is a valid characteristic function of a probability distribution with finite variance, the Lyapunov exponent and the integrated density of states can be obtained explicitly. This inverse construction may allow one to identify further families of disorder distributions and their corresponding exactly solvable energy–disorder trajectories. We leave the systematic exploration of this possibility for future work.

\section*{Acknowledgements}
This work was financially supported by the
Russian Science Foundation (project No. 25-72-00135).
This research was also supported in part through computational resources of the HPC facilities at HSE University. 

\section*{Appendix A: Calculation of the integral}

To evaluate the integral in Eq.\eqref{eq:fourier_inv_measure}, we first consider the auxiliary integral:
\begin{equation}
    I(t) = \int_\mathbb{R}e^{it/z} C_{\mu,a}(z) dz = \frac{a}{\pi}  \int_{-\infty}^{+\infty} \frac{e^{it/z} \mathrm{d} z}{(z-\mu)^2 + a^2},
\end{equation}
where $a>0$.

Performing the substitution $u=1/z$, we obtain:
\begin{eqnarray}
    I(t) = \frac{a}{\pi} \int_{-\infty}^{+\infty} \frac{e^{itu} \mathrm{d} u}{(\mu^2 + a^2) u^2 - 2 \mu u + 1} = \nonumber \\ =\frac{1}{\pi} \int_{-\infty}^{+\infty} \frac{s e^{itu} \mathrm{d}u}{(u-m)^2 + s^2},
\end{eqnarray}
with
\begin{eqnarray}
    m = \frac{\mu}{\mu^2 + a^2}, \quad s = \frac{a}{\mu^2 + a^2}.
\end{eqnarray}

The last integral can be reduced to a standard form 
\begin{equation}
    J(k) = \int_{-\infty}^{+\infty} \frac{e^{ikx} \mathrm{d}x}{1+x^2},
\end{equation}
by introducing $x = (u-m)/s$ and $k=st$. Using the residue theorem, we find:
\begin{equation}
    J(k) = \pi e^{-|k|}.
\end{equation}

Returning to the original parameters, we obtain:
\begin{equation}
    I(t) = \operatorname{exp}\left(i \frac{\mu t}{\mu^2 + a^2} - \frac{a |t|}{\mu^2 + a^2} \right).
\end{equation}

Finally, applying this result twice yields the expression in Eq.~\eqref{eq:fourier_inv_measure}.

  \section*{Appendix B: Fourier representation of the first-order correction to the stationary measure}

Throughout this Appendix, we focus on the positive-energy solvable trajectory $E=E_*(W)$. The disorder strength $W$ is fixed, and the energy is varied as $E=E_*+\delta E$. For brevity, we use the notation $\mathcal{G}(E)\equiv\overline{G^R}(E,W)$. Consequently, the disorder density $Q_W$ and the trajectory parameters $A$, $B$, $\mu$, and $g$ are kept fixed.

At fixed disorder strength $W>0$, the smooth energy dependence of the Lyapunov exponent allows us to expand it in the vicinity of the exactly solvable trajectory as
\begin{equation}
    \gamma(E,W)=\gamma_*(W) + \gamma_1(W)\delta E + \gamma_2(W)(\delta E)^2 + O(\delta E^3),
\end{equation}
where $\delta E=E-E_*(W)$ and
\begin{equation}
    \gamma_j(W) = \left. \frac{1}{j!} \frac{\partial^j\gamma(E,W)}{\partial E^j} \right|_{E=E_*(W)}.
\end{equation}
Expanding the energy derivative and using the Thouless relation, we obtain
\begin{eqnarray}
    \frac{\partial\gamma}{\partial E} = \gamma_1+2\gamma_2\delta E + O(\delta E^2) = \operatorname{Re}\mathcal{G}(E).
\end{eqnarray}
Introducing the expansion
\begin{equation}
    \mathcal{G}(E) = \mathcal{G}_* + \mathcal{G}_1\delta E + O(\delta E^2),
\end{equation}
and matching terms of equal order in $\delta E$, we find
\begin{equation}\label{eq:gamma2_P1}
    \gamma_1 = \operatorname{Re} \left\{\mathcal{G}_*\right\}; \quad \gamma_2 = \frac{1}{2} \operatorname{Re}\left\{\mathcal{G}_1\right\}.
\end{equation}

Let $R_E(x)$ denote the probability density of $X=\epsilon+Z_L+Z_R$. Since the two cavity variables are statistically independent and have the stationary density $P_E$, we obtain
\begin{eqnarray}
    R_E = Q_W * P_E * P_E = Q_W * P_* * P_* + 2 \delta E \cdot \nonumber \\ \cdot (Q_W * P_* * P^{(1)}) + O(\delta E^2) = \nonumber \\ = R_* + \delta E \cdot R_1 + O(\delta E^2),
\end{eqnarray}
with
\begin{equation}
    R_* = Q_W * P_* * P_*, \quad R_1 = 2Q_W * P_* * P^{(1)}.
\end{equation}

Therefore
\begin{eqnarray}
    \mathcal{G}(E) = \int \frac{R_E(x) \mathrm{d}x}{E+i0-x} = \mathcal{G_*} + \mathcal{G}_1 \delta E + O(\delta E^2),
\end{eqnarray}
where
\begin{equation}
    \mathcal{G_*} = \int \frac{R_*(x) \mathrm{d}x}{E_*+i0-x},
\end{equation}
\begin{equation}
    \mathcal{G}_1 = \int \left(\frac{R_1(x) \mathrm{d}x}{E_*+i0-x} - \frac{R_*(x) \mathrm{d}x}{(E_*+i0-x)^2} \right),
\end{equation}
and $\mathcal{G_*}$ coincides with Eq.\eqref{eq:green_closed}.

We evaluate the two contributions to $\mathcal{G}_1$ separately:
\begin{equation}
    \begin{split}
        \mathcal{G}_1 &= I_1 + I_2, \\
        I_1 &= -\int_{\mathbb{R}} \frac{R_*(x) \mathrm{d}x}{(E_*+i0-x)^2}, \\
        I_2 &= \int_{\mathbb{R}} \frac{R_1(x) \mathrm{d}x}{E_*+i0-x}.
    \end{split}
\end{equation}
$I_1$ can be evaluated analytically:
\begin{equation}\label{eq:I1_analytic}
    \begin{split}
        I_1 = -\frac14 \sum_{s=\pm 1, t=\pm 1} \frac{1}{(E_* - 2\mu - sA+i(2g+tB))^2}.
    \end{split}
\end{equation}
To evaluate $I_2$, we first determine $P^{(1)}(z)$:
\begin{equation}\label{eq:I2_integral_representation}
    I_2 = 2 \int_{-\infty}^{+\infty} P^{(1)}(y) H(y) \mathrm{d}y,
\end{equation}
with
\begin{equation}
    \begin{split}
        H(y) = \iint \frac{Q_W(\epsilon) P_*(z) \mathrm{d} \epsilon \mathrm{d}z}{E_* - y - \epsilon - z + i0} = \\ = \frac{E_* - y - \mu + i g}{(E_* - y - \mu + i g)^2 - A^2}.
    \end{split}
\end{equation}

To obtain $P^{(1)}(z)$ we introduce the projective angle:
\begin{equation}
    z = \tan \theta, \quad p^{(1)}(\theta) = (1+z^2) P^{(1)}(z), \quad -\frac{\pi}{2}<\theta<\frac{\pi}{2}.
\end{equation}
The angular density $p^{(1)}(\theta)$ can be presented in the form of a Fourier series:
\begin{equation}\label{eq:p1_fourier_expansion}
    p^{(1)}(\theta) = \frac{1}{\pi}  \sum_{n \ne 0}^\infty c_n e^{- 2 i n \theta} = \frac{2}{\pi} \sum_{n=1}^\infty \left(a_n \cos(2 n \theta) + b_n \sin(2 n \theta) \right),
\end{equation}
where
\begin{eqnarray}
    c_n = \int_{-\pi/2}^{\pi/2} p^{(1)}(\theta) e^{2 i n \theta} \mathrm{d} \theta = a_n +i b_n,
\end{eqnarray}
and $c_{-n} = c_n^*, c_0 = 0$ since $p^{(1)}(\theta)$ is real for all $\theta \in (-\pi/2;\pi/2)$ and $\int_{-\pi/2}^{\pi/2} p^{(1)}(\theta) \mathrm{d} \theta = 0$.

\begin{figure*}[t]
    \centering
    \includegraphics[width=1.0\textwidth]{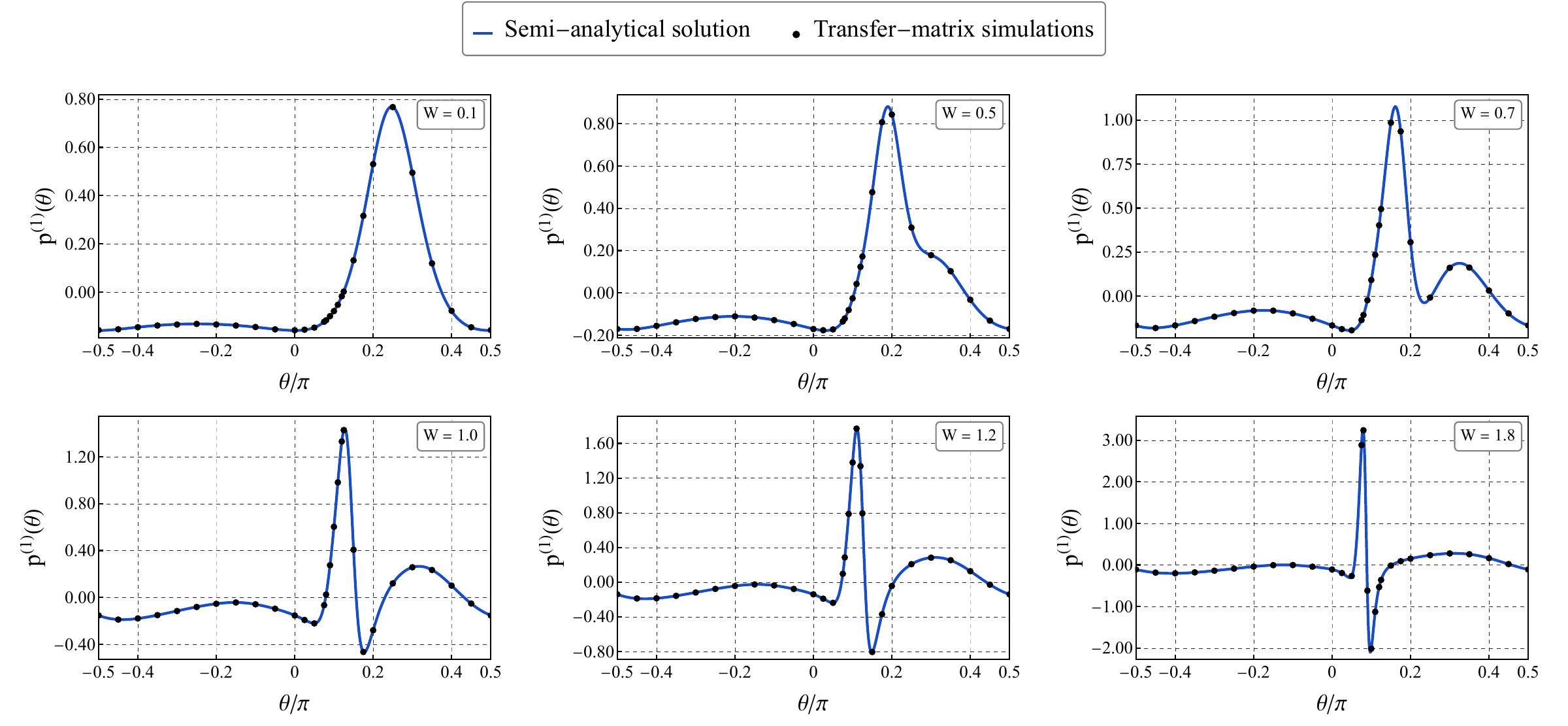}
    \caption{Comparison of the semi-analytical and numerical results for the first-order correction to the stationary angular density, $p^{(1)}(\theta)$, for different disorder strengths $W$. The solid blue curves represent the semi-analytical results obtained from the Fourier expansion in Eq.\eqref{eq:p1_fourier_expansion} by solving the truncated linear system \eqref{eq:cn_system_solution} with $N_{\text{cut}}=100$ Fourier harmonics. The black dots denote the results of transfer-matrix simulations obtained from a symmetric finite difference of the Fourier moments at the vicinity of the positive-energy solvable trajectory $E_*(W)\pm\delta E$, with $\delta E=10^{-2}$. For each disorder strength, $L=10^4$ independent trajectories of $N=2\times10^7$ iterations each were generated. Good agreement between the two approaches is observed throughout the investigated disorder range.}
    \label{fig:p1_all_W}
\end{figure*}

With
\begin{equation}
    u = e^{2i\theta} = \frac{1+iz}{1-iz},
\end{equation}
the Riccati map \eqref{recursion} becomes:
\begin{equation}
    u' = \Phi_t(u) = \frac{E - \epsilon + (E - \epsilon +2i) u}{E - \epsilon -2i + (E - \epsilon)u},
\end{equation}
with $t = E - \epsilon$.

Let us define the Fourier moments of the full stationary measure,
\begin{equation}\label{eq:Fourier_Cm}
    C_m(E)=\int_{-\pi/2}^{\pi/2} p_E(\theta)e^{2im\theta} \mathrm{d}\theta = \langle u^m \rangle_E, \quad m \ge 0
\end{equation}
In the vicinity of the exact trajectory we obtain:
\begin{equation}
    C_m(E) = C_{m*} + \delta E \cdot c_m + O(\delta E^2).
\end{equation}

For fixed $(E - \epsilon)$, we can expand:
\begin{equation}
    \left[\Phi_t(u)\right]^{m} = \sum_{n=0}^\infty \mathcal{K}_{mn}(E - \epsilon) u^n,
\end{equation}
The pole of $\Phi_t(u)$ lies outside the unit circle for real $t$, so that this Taylor expansion converges on $|u|=1$. The coefficients are
\begin{align}\label{eq:Kmn}
    \mathcal K_{mn}(t) = &\sum_{j=0}^{\min(m,n)}(-1)^{n-j} \binom{m}{j}\binom{m+n-j-1}{n-j} \nonumber\\ &\times \frac{t^{m+n-2j}(t+2i)^j}{(t-2i)^{m+n-j}}.
\end{align}
Stationarity condition leads to
\begin{equation}\label{eq:stationary_distribution_C_m}
    C_m(E) = \sum_{n=0}^\infty A_{mn}(E) C_n(E),
\end{equation}
with
\begin{equation}
    A_{mn}(E) = \int Q_W(\epsilon) \mathcal{K}_{mn}(E - \epsilon) \mathrm{d} \epsilon.
\end{equation}

Differentiating Eq.\eqref{eq:stationary_distribution_C_m} with respect to $E$ at fixed $W$ and setting $E = E_*$ yields, for $m\ge1$,
\begin{equation}\label{eq:linear_system}
    \sum_{n=1}^\infty (\delta_{mn} - A_{mn}^*) c_n = s_m,
\end{equation}
with
\begin{eqnarray}
    \begin{gathered}
        A_{mn}^* = A_{mn} (E_*), \\
        s_m = \int \mathrm{d} zP_*(z) \int \mathrm{d} \epsilon Q_W(\epsilon) \cdot  \\ \cdot  \frac{\partial}{\partial E} \left\{\left(\frac{E - \epsilon - z + i}{E - \epsilon - z - i}\right)^m \right\} \Bigg|_{E=E_*}.
    \end{gathered}
\end{eqnarray}

\begin{figure*}[t]
    \centering
    \includegraphics[width=1.0\textwidth]{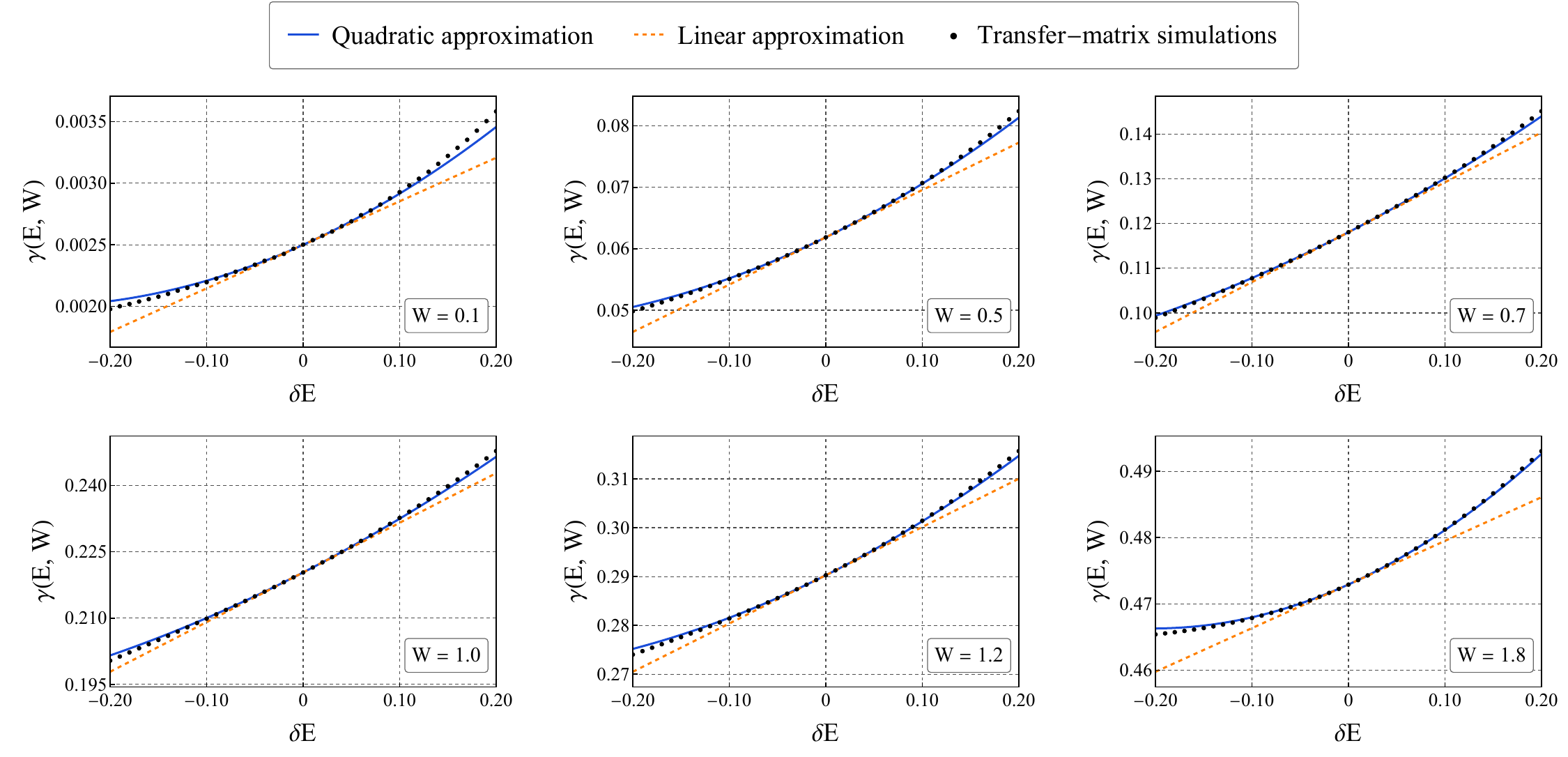}
    \caption{Comparison of the energy dependence of the Lyapunov exponent obtained from the expansion around the positive-energy solvable trajectory with the results of transfer-matrix simulations for different disorder strengths $W$. The solid blue curves represent the quadratic approximation $\gamma_*+\gamma_1\delta E+\gamma_2(\delta E)^2$, where $\delta E=E-E_*(W)$, whereas the dashed orange curves correspond to the linear approximation. The black dots denote the numerical results averaged over $L=100$ independent disorder realizations, each comprising $N=5\times10^6$ iterations. The vertical lines $\delta E = 0$ correspond to the exactly solvable energies $E_*(W)$.}
    \label{fig:gamma_on_E_all_W}
\end{figure*}

To evaluate these integrals, we define:
\begin{eqnarray}
    \mathcal{M}_1(\zeta) &= \int_{-\infty}^\infty \frac{q_B(x)}{\zeta - x} \mathrm{d} x, \quad \operatorname{Im}\zeta\ne0.
\end{eqnarray}
For the two half-planes,
\begin{equation}\label{eq:M1}
    \mathcal M_1=
    \begin{cases}
        -\dfrac{i}{2B}\left[ \psi\!\left(\dfrac34-\dfrac{i\zeta}{4B}\right)-\psi\!\left(\dfrac14-\dfrac{i\zeta}{4B}\right)\right], & \operatorname{Im}\zeta>0,\\
        \phantom{-}\dfrac{i}{2B}\left[\psi\!\left(\dfrac34+\dfrac{i\zeta}{4B}\right)-\psi\!\left(\dfrac14+\dfrac{i\zeta}{4B}\right)\right], & \operatorname{Im}\zeta<0.
    \end{cases}
\end{equation}
The two branches satisfy $\mathcal M_1(\zeta^*)=\mathcal M_1(\zeta)^*$. For $p\ge1$,
\begin{equation}
    \mathcal M_p(\zeta) =\int\frac{q_B(x)}{(\zeta-x)^p}\mathrm{d}x =\frac{(-1)^{p-1}}{(p-1)!} \frac{\mathrm{d}^{p-1}}{\mathrm{d}\zeta^{p-1}}\mathcal M_1(\zeta),
\end{equation}
and for the full pair-sech disorder,
\begin{equation}\label{eq:Mp}
    M_p(\zeta) = \int \frac{Q_W(\epsilon)}{(\zeta-\epsilon)^p}\mathrm{d}\epsilon = \frac12\left[\mathcal M_p(\zeta-A)+\mathcal M_p(\zeta+A)\right].
\end{equation}
Notice that all arguments needed below lie in the lower half-plane, so the second line of Eq.~\eqref{eq:M1} must be used.

For $m,n\ge1$, $\mathcal K_{mn}$ has no constant or first-order pole term in $(t-2i)^{-1}$ and may be written as
\begin{equation}
    \mathcal{K}_{mn} (t) = \sum_{p=2}^{m+n} \varkappa_{mn}^{(p)} (t-2i)^{-p},
\end{equation}
where
\begin{equation}\label{eq:kappamn_closed}
    \begin{split}
        \varkappa_{mn}^{(p)} = (2i)^p \sum_{j=0}^{\operatorname{min}(m, n)} (-1)^{n-j} \binom{m}{j} \binom{m+n-j-1}{n-j} \cdot \\ \cdot \sum_{l=0}^{\operatorname{min}(j, p)} 2^l \binom{j}{l} \binom{m + n - 2j}{p-l}.
    \end{split}
\end{equation}

It follows that
\begin{equation}\label{eq:Amn_closed}
    \begin{split}
        A_{mn}^* &= \sum_{p=2}^{m+n} \varkappa_{mn}^{(p)} M_p(E_* - 2i).
    \end{split}
\end{equation}
Similarly, one has
\begin{equation}
    \begin{split}\label{eq:sm_closed}
        s_m &= -im \sum_{\sigma = \pm 1} \sum_{p = 2}^{m+1} \binom{m-1}{p-2} (2i)^{p-2} \cdot \\ &\cdot M_p(E_* - \mu -i(g + \sigma B + 1)).
    \end{split}
\end{equation}
For a finite Fourier cutoff $N_\text{cut}$, Eqs.~\eqref{eq:linear_system}, \eqref{eq:Amn_closed}, and \eqref{eq:sm_closed} define the numerical approximation
\begin{equation}\label{eq:cn_system_solution}
    \boxed{\mathbf{c}_{N_\text{cut}} = (\mathbf{I} - \mathbf{A}_{N_\text{cut}})^{-1} \mathbf{s}_{N_\text{cut}}}
\end{equation}
The convergence must be checked by increasing $N_\text{cut}$. Useful independent sum rules follow from the exact first-order coefficient
\begin{eqnarray}\label{eq:sum_rule}
    \begin{gathered}
        2\sum_{\substack{n\ge1\\ n\ \mathrm{odd}}} \frac{\operatorname{Re}c_n}{n} = \gamma_1 = \frac{\sqrt{\Delta-1}}{9\Delta-7} \\
        2\sum_{\substack{n\ge1\\ n\ \mathrm{odd}}} \frac{\operatorname{Im}c_n}{n} = \pi \overline{\nu}(E_*, W) = \frac{\sqrt{2}(3\Delta - 2)}{(9\Delta - 7)}
    \end{gathered}
\end{eqnarray}

Substituting the Fourier representation into Eq.~\eqref{eq:I2_integral_representation} and then into Eq.~\eqref{eq:gamma2_P1} yields the final result
\begin{eqnarray}
    \begin{gathered}
        \gamma_2 = \frac12 \operatorname{Re} I_1 + \operatorname{Re} \Bigg\{\frac12 \sum_{\sigma = \pm 1} \frac{2i}{(E_* - \mu - \sigma A + ig + i)^2} \cdot \\ \cdot \sum_{n=1}^\infty \left(-\frac{E_*-\mu - \sigma A + ig - i}{E_* - \mu - \sigma A+ig +i}\right)^{n-1} c_{-n} \Bigg\}.
    \end{gathered}
\end{eqnarray}

Owing to the symmetry $\gamma(-E,W)=\gamma(E,W)$, the corresponding expansion around the negative-energy trajectory is obtained by changing the sign of the linear term, whereas the quadratic coefficient remains unchanged.

We next discuss the numerical implementation and verification of the Fourier expansion obtained above. The Fourier coefficients $c_n$ were calculated by solving the truncated linear system \eqref{eq:cn_system_solution} with the matrix elements and the source vector given by Eqs.~\eqref{eq:Amn_closed} and \eqref{eq:sm_closed}, respectively. The numerical calculations were performed using 512-bit arithmetic to suppress numerical errors arising from cancellations of large terms in Eqs.\eqref{eq:Amn_closed} and \eqref{eq:sm_closed}.

The accuracy of the obtained Fourier coefficients was examined using the sum rules~\eqref{eq:sum_rule}. The convergence of the corresponding partial sums generally becomes slower with increasing disorder strength, reflecting the increasing contribution of higher Fourier harmonics. Nevertheless, for $N_{\mathrm{cut}}=100$, the relative deviations from the exact expressions for $\gamma_1$ and $\overline{\nu}(E_*,W)$ do not exceed $5.4\times10^{-5}$ and $6\times10^{-6}$, respectively, throughout the investigated disorder range. The agreement with both exact expressions provides a consistency check for the real and imaginary parts of the calculated Fourier coefficients.

To independently verify the obtained first-order correction $p^{(1)}(\theta)$, we also calculated the Fourier coefficients using the transfer-matrix method described in Sec. IV. The numerical estimates of the coefficients were obtained from the symmetric finite difference
\begin{equation}
    c_m^{\mathrm{TM}} \simeq \frac{C_m(E_*+\delta E)-C_m(E_*-\delta E)}{2\delta E},
\end{equation}
where the Fourier moments defined in Eq.~\eqref{eq:Fourier_Cm} were evaluated as
\begin{equation}
    C_m(E)\simeq\frac{1}{LN} \sum_{l=1}^{L}\sum_{n=1}^{N} \exp\left[2im\theta_n^{(l)}(E)\right].
\end{equation}
Here, $\theta_n^{(l)}(E)$ denotes the projective angle obtained after the $n$th iteration of the transfer-matrix recursion for the $l$th independent disorder realization. For each realization, the same sequence of on-site energies was used at both energies $E_*\pm\delta E$. The calculations were performed at fixed disorder strength using $L=10^4$ independent trajectories, each comprising $N=2\times10^7$ iterations, and a symmetric energy displacement $\delta E=10^{-2}$.

In Fig. \ref{fig:p1_all_W}, we present a comparison of the semi-analytical and numerical results for $p^{(1)}(\theta)$ reconstructed from the first 100 Fourier harmonics. With increasing disorder strength, the first-order correction develops a progressively sharper positive maximum followed by a pronounced negative minimum. Good agreement between the two approaches is observed throughout the investigated disorder range, with the root-mean-square deviation remaining below $8\times10^{-4}$. These results provide an independent numerical verification of the first-order correction to the stationary measure obtained within the present approach.

Fig.~\ref{fig:gamma_on_E_all_W} compares the energy dependence of the Lyapunov exponent obtained from the expansion around the exactly solvable trajectory with the results of direct transfer-matrix simulations obtained after $N = 5\cdot10^6$ iterations of $L=100$ trajectories. For all considered disorder strengths, the inclusion of the quadratic term substantially improves the agreement with the numerical results compared with the linear approximation. Over the energy interval $|\delta E|\leq 0.2$, the root-mean-square deviation is reduced by a factor ranging from approximately 4 to 14, depending on the disorder strength.

The relative accuracy of the quadratic approximation generally improves with increasing disorder strength. This behavior is partly related to the decreasing relative sensitivity of the Lyapunov exponent to energy. In particular, the exact expressions yield $\gamma_1/\gamma_* \to \sqrt{2}$ in the weak-disorder limit, whereas $\gamma_1/\gamma_* \to 0$ in the strong-disorder limit. In the weak-disorder regime, higher-order energy corrections are also influenced by the dispersion relation of the clean system.

%\clearpage

\nocite{apsrev42Control}
\bibliographystyle{apsrev4-2}
\bibliography{apssamp}% Produces the bibliography via BibTeX.

\end{document}